\documentclass{pas}

\usepackage{multirow}
\usepackage{xcolor}

\begin{document}

\lefttitle{Publications of the Astronomical Society of Australia}
\righttitle{Simpson, Bolejko \& Walters}

\jnlPage{1}{6}
\jnlDoiYr{2026}
\doival{10.1017/pasa.xxxx.xx}

\articletitt{Research Paper}

\title{Phantom dark energy does not necessarily imply a Big Rip}

\author{{Gawain Simpson}$^{1}$, {Krzysztof Bolejko}$^{1}$ and {Stephen Walters}$^{1}$}

\affil{$^1$School of Natural Sciences, Sciences and Engineering, University of Tasmania, PO Box 807, TAS 7006, Australia}

\corresp{Gawain Simpson, Email: gawain.simpson@utas.edu.au}

\history{(Received xx xx xxxx; revised xx xx xxxx; accepted xx xx xxxx)}

\begin{abstract}

The possibility of a future Big Rip singularity is one of the most dramatic consequences proposed for phantom dark energy models with an equation of state parameter $w<-1$. In the standard homogeneous and isotropic Friedmann--Lema\^{i}tre--Robertson--Walker (FLRW) framework,  phantom equation of state leads to  divergence of the expansion rate and the energy density of dark energy, resulting in the Big Rip. However, this conclusion relies on the assumption that the Universe remains perfectly homogeneous and isotropic at late times.

In this work, we investigate whether $w<-1$ necessarily implies a Big Rip when inhomogeneous cosmic degrees of freedom are included. Using a silent-universe framework, we examine the influence of shear and Weyl curvature on the future evolution of phantom cosmologies. We find that sufficiently large inhomogeneities can alter the late-time dynamics and prevent the divergence associated with a Big Rip, even when the effective equation of state remains in the phantom regime.

Our results demonstrate that measurements of $w<-1$ alone is not sufficient to determine the ultimate fate of the Universe. Instead, the occurrence of a Big Rip depends on the interplay between dark-energy dynamics and the evolution of cosmic inhomogeneities. These findings highlight the importance of going beyond homogeneous FLRW models when considering the long-term fate of phantom cosmologies.

\end{abstract}

\maketitle

\section{Introduction}

In Friedmann–Lemaître–Robertson–Walker (FLRW) cosmologies, the future evolution of the Universe is governed by the relative contributions of matter, curvature, and dark energy. In the absence of dark energy, expansion either decelerates indefinitely or eventually re-collapses in a Big Crunch, depending on the total energy density. Dark energy qualitatively alters this behaviour and gives rise to several distinct late-time outcomes.

In homogeneous FLRW cosmologies, phantom dark energy ($w < -1$) causes the dark-energy density to diverge with time, leading to a finite-time singularity known as the Big Rip, in which the scale factor diverges \citep{cal03}. In the standard FLRW picture, the divergence of expansion ultimately overcomes the binding of structures on progressively smaller scales.
This process could be viewed as the appearance of fictitious forces \citep{Glanville2020} that eventually overcome the internal binding interactions.
The detailed disruption of bound systems, however, depends on their local gravitational dynamics and is not modelled here.
Current observational constraints do not rule out phantom dark energy. For example, the \textit{Planck 2018} results, when combined with baryon acoustic oscillation and supernova data, found $w=-1.028\pm0.031$ \citep{Planck2020}.
However, this conclusion relies on the assumptions that the equation of state remains in the phantom regime indefinitely and that the Universe remains homogeneous and isotropic.

In this work, we use the term ``Big Rip'' specifically to refer to the finite-time divergence of the expansion associated with the standard phantom FLRW solution. This should be distinguished from the subsequent disruption of bound structures, which depends on the dynamics of the local gravitational environment. Our analysis therefore asks whether the cosmological divergence underlying the standard Big-Rip scenario necessarily develops once inhomogeneous degrees of freedom are included. We do not model the internal dynamics of bound systems such as galaxies or atoms; rather, we investigate whether the expansion reaches the divergent regime that, in the homogeneous FLRW picture, ultimately leads to their disruption.

The Big Rip is therefore not a general consequence of measuring an equation of state satisfying $w<-1$. Rather, it is a prediction of the homogeneous FLRW framework. When additional degrees of freedom associated with cosmic inhomogeneity are included, the future evolution may differ from this idealised picture. In particular, shear and Weyl curvature can modify the expansion dynamics and potentially prevent the divergence required for a Big Rip. Thus, while $w<-1$ is sufficient to produce a Big Rip in the simplest phantom FLRW models, it is not by itself sufficient to determine the ultimate fate of the Universe.

We investigate inhomogeneous effects using a 1+3 silent-universe framework, in which neighbouring worldlines evolve without pressure gradients or gravitational radiation propagating between them. This ``silence'' assumption provides a simplified description of inhomogeneous cosmological regions in which quantities such as the expansion, shear, and Weyl curvature evolve locally.

In this paper we argue that a measurement of $w<-1$ is not, by itself, sufficient to conclude that the Universe will end in a Big Rip. 
In Section~\ref {bigrip} we provide the definition of the Big Rip. 
In Section~\ref{parametrisation} we first show that different parameterisations of the dark-energy equation of state, all consistent with present observations, can predict qualitatively different future evolutions. We then examine a second assumption underlying the standard Big-Rip scenario: the homogeneity and isotropy of the Universe. In Section~\ref{silent} we introduce a 1+3 silent-universe framework that incorporates inhomogeneities through shear and Weyl curvature, allowing us to test how these additional degrees of freedom modify the future evolution. In Section~\ref{results} we present numerical solutions showing that sufficiently large shear and Weyl curvature can stabilise the expansion and prevent a Big Rip, even when $w<-1$. In Section~\ref {conjecture} we discuss the implication of the Big Rip in terms of the Curvature Conjecture showing that the Big Rip is associated with the divergence of the spacetime Ricci scalar ${}^{(4)}R \to +\infty$ and vanishing of the spatial Ricci scalar ${}^{(3)}R \to 0$. Finally, in Section~\ref{conclusions} we discuss the broader implications of these results for interpreting observational constraints on phantom dark energy.

\section{Definition of the Big Rip}\label{bigrip}

In FLRW cosmology, the Big Rip is characterised by the divergence of the scale factor at a finite cosmic time
$t_{_{\mathrm{BR}}}$ \citep{cal03}:
\begin{equation}
\lim_{t \to t_{\mathrm{BR}}^-} a(t) = +\infty.
\end{equation}

In inhomogeneous and/or anisotropic cosmological models, where the expansion may depend on position and direction, a more general characterisation of the Big Rip can be formulated in terms of the proper spatial volume element.

Consider a cosmological spacetime $(\mathcal M,g_{\mu\nu})$ equipped with a preferred, future-directed, hypersurface-orthogonal unit timelike congruence $u^\mu$, with $u^\mu u_\mu=-1$.
A \emph{generalised Big Rip singularity} occurs along a
comoving worldline at a finite proper time
$\tau_{_{\mathrm{BR}}}$ if
\begin{equation}
\begin{aligned}
\lim_{\tau\to\tau_{\mathrm{BR}}^-} V(\tau) &= +\infty,\\
\lim_{\tau\to\tau_{\mathrm{BR}}^-} \theta(\tau) &= +\infty,\\
\lim_{\tau\to\tau_{\mathrm{BR}}^-} \rho_{\mathrm{\Lambda}}(\tau)
&= +\infty.
\end{aligned}
\end{equation}
Here $V$ denotes the proper volume of an infinitesimal
comoving fluid element transported along the congruence,
$\theta=\nabla_\mu u^\mu$ is the expansion scalar, and
$\rho_{\mathrm{\Lambda}}$ is the dark-energy density measured
in the specified frame.

The proper spatial volume element is given by
\begin{equation}
dV = \sqrt{h}\,d^3x,
\end{equation}
where $h=\det(h_{ij})$ and $h_{ij}$ is the induced
spatial metric on hypersurfaces orthogonal to $u^\mu$.

The volume evolves according to
\begin{equation}
\frac{1}{V}\frac{dV}{d\tau}=\theta.
\end{equation}
Consequently, for an initially finite, positive
$V(\tau_0)$, the volume-divergence condition is
equivalent to
\begin{equation}
\lim_{\tau\to\tau_{\mathrm{BR}}^-}
\int_{\tau_0}^{\tau}\theta(\tau')\,d\tau'
=+\infty.
\end{equation}

\subsection{FLRW limit}

For an FLRW cosmology, $V\propto a^3$ and $\theta=3H$. Thus, the generalised definition recovers the conventional Big Rip behaviour associated with phantom dark energy:
\begin{equation}
a\to+\infty,\quad H\to+\infty,\quad
\rho_{\mathrm{\Lambda}}\to+\infty
\quad\text{as}\quad t\to t_{\mathrm{BR}}^-,
\quad t_{\mathrm{BR}}<\infty.
\end{equation}

\subsection{Curvature at the Big Rip}

A Big Rip singularity can have consequences for both the four-dimensional spacetime curvature and the intrinsic curvature of three-dimensional spatial hypersurfaces. Here, we examine their behaviour, treating these curvature properties as consequences of the generalised Big Rip rather than as part of its definition.

The four-dimensional Ricci scalar is related to the trace of the energy-momentum tensor through Einstein's field equations:
\begin{equation}
{}^{(4)}R = -8\pi G T,
\end{equation}
where $T=g^{\mu\nu}T_{\mu\nu}$. We assume that dark energy is included in the energy-momentum tensor, with energy density $\rho_{_{\mathrm{\Lambda}}}$ and pressure
$p_{_{\mathrm{\Lambda}}}$, rather than represented by an explicit cosmological constant term, i.e., $\Lambda=0$.

For a perfect fluid, this becomes
\begin{equation}
{}^{(4)}R = 8\pi G(\rho-3p).
\end{equation}

If the dark-energy contribution dominates the trace of the energy-momentum tensor near the Big Rip and obeys
$p_{_{\mathrm{\Lambda}}}=w\rho_{_{\mathrm{\Lambda}}}$, with $w<-1$, then
\begin{equation}\label{DEBR}
{}^{(4)}R \simeq
8\pi G(1-3w)\rho_{_{\mathrm{\Lambda}}}
\longrightarrow +\infty.
\end{equation}

Let us now consider the intrinsic curvature of the three-dimensional spatial hypersurfaces orthogonal to the timelike congruence $u^\mu$.

In FLRW cosmology, the three-dimensional Ricci scalar is given by
\begin{equation}
{}^{(3)}R = \frac{6k}{a^2},
\end{equation}
where $k$ is the spatial curvature parameter.
Consequently, as the Big Rip is approached and
$a\to+\infty$, the intrinsic spatial curvature
vanishes:
\begin{equation}
\lim_{t\to t_{\mathrm{BR}}^-} {}^{(3)}R = 0.
\end{equation}

For inhomogeneous and/or anisotropic cosmological models, the three-dimensional Ricci scalar is related to the local expansion, energy density, and shear through the Hamiltonian constraint \citep{Bolejko2018a}:
\begin{equation}\label{3R}
{}^{(3)}R =
16\pi G\rho
-\frac{2}{3}\theta^2
+2\sigma^2,
\end{equation}
where $\rho$ is the total energy density measured by observers comoving with $u^\mu$, and $\sigma^2=\frac{1}{2}\sigma_{\mu\nu}\sigma^{\mu\nu}$ is the shear scalar.

Unlike the FLRW case, the asymptotic behaviour of ${}^{(3)}R$ is not determined by the divergence of the expansion scalar and dark-energy density alone. It depends on the relative contributions of the energy density, expansion, and shear.

In particular, the condition
\begin{equation}
\lim_{\tau\to\tau_{\mathrm{BR}}^-}
{}^{(3)}R = 0
\end{equation}
requires the combined contributions of the energy density, expansion, and shear in the Hamiltonian constraint to approach zero, despite their potentially divergent individual terms.

We therefore propose the following conjecture for the class of inhomogeneous cosmological models considered in this work:

\medskip
\noindent\textbf{Conjecture (Curvature at the Big Rip).}
As a generalised Big Rip singularity is approached, the four-dimensional Ricci scalar diverges, while the intrinsic three-dimensional Ricci scalar approaches zero:
\begin{equation}
\lim_{\tau\to\tau_{\mathrm{BR}}^-}
{}^{(4)}R = +\infty, \qquad
\lim_{\tau\to\tau_{\mathrm{BR}}^-}
{}^{(3)}R = 0.
\end{equation}

The first condition is necessary for the Big Rip to be a  curvature singularity. The second suggests an inflation-like effect taken to the extreme, where the runaway expansion erases the intrinsic spatial curvature while driving spacetime towards a singularity. The conjecture is consistent with the asymptotic behaviour of FLRW cosmologies dominated by phantom dark energy. Its validity in inhomogeneous
cosmological models will be investigated numerically in the following sections.

\section{Why measuring $w<-1$ is not sufficient to predict a Big Rip}\label{parametrisation}

The existence of phantom dark energy ($w<-1$) is often associated with a future Big Rip within the homogeneous FLRW framework.
This conclusion, however, requires more than simply measuring $w<-1$. It depends both on how the equation of state is extrapolated into the future and on the assumptions used to model the spacetime geometry. In this section we examine the first of these issues by showing that different parameterisations of $w(a)$, all of which may be consistent with current observations, can predict qualitatively different future evolutions.

For a dark-energy-dominated universe with constant $w$, the Hubble parameter H evolves as
\begin{equation}
H^2= \frac{8 \pi G}{3} \rho_{_\Lambda}a^{-3(1+w)}, \label{Hubble_evolution}
\end{equation} 
where $\rho_{_\Lambda}$ is the dark energy density, $a$ is the scale factor and $w$ is the cosmological equation of state.

For the case of the cosmological constant, we have
\begin{equation}
w = w_0 = -1,
\end{equation} 
implying a constant energy density and an asymptotic Hubble parameter approximately 80\% of the present-day value ($\sqrt{\Omega_\Lambda}H_0$).

\begin{figure}
\includegraphics[width=8.5cm]{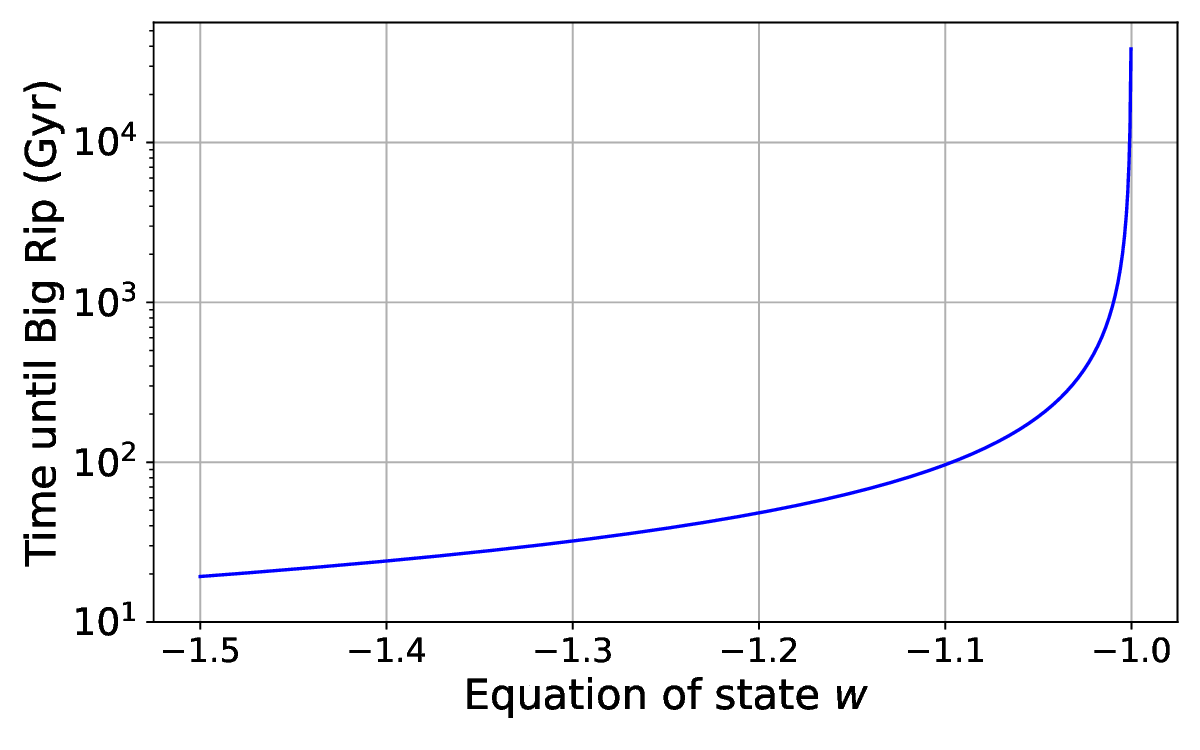}
\caption{\label{fig:Big_Rip_time_vs_w}Time to a Big Rip as a function of  $w$. The time to a Big Rip rapidly increases as $w$ approaches $-1$.}
\end{figure}

If the equation of state of dark energy is $w < -1$, the positive expansion rate leads to an increase of dark energy density
\begin{equation}
\dot{\rho}_\Lambda = -3 H \rho_\Lambda (1+w) > 0.  \\
\end{equation} 
Within the homogeneous FLRW framework, the increasing dark-energy density 
leads to a positive feedback loop, which results in the increase of the expansion rate, which further increases the expansion rate. Eventually, this feedback loop leads to finite-time divergence of the expansion rate and energy density, which results in the Big Rip (cf. Section \ref{bigrip}).
The time to the Big Rip rapidly increases as $w$ approaches -1, as shown in Figure \ref{fig:Big_Rip_time_vs_w}.

\begin{figure}[h]
\includegraphics[width=8.5cm]{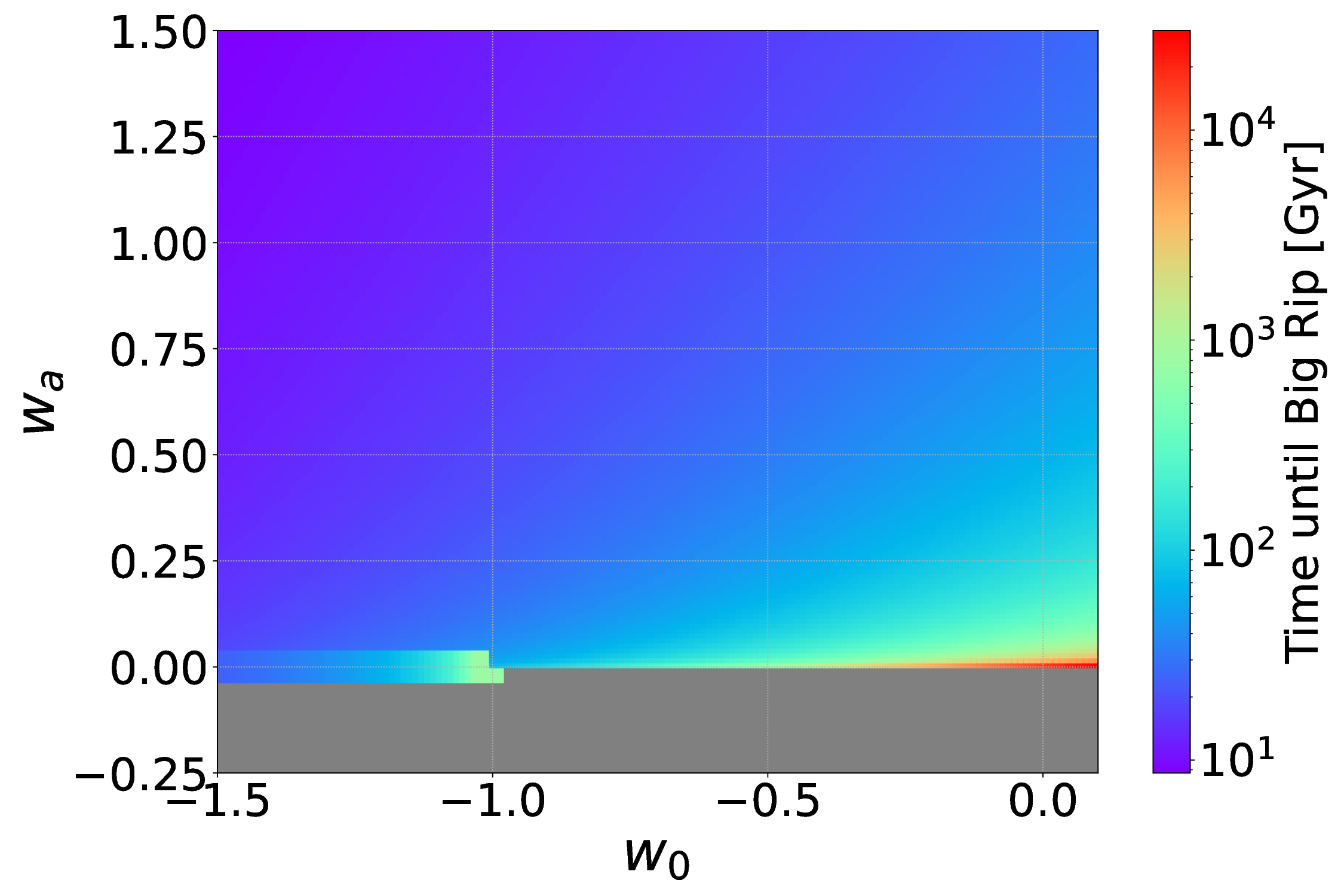}
\caption{\label{fig:Big_Rip_time_in_CPL_dark_energy}Time until a Big Rip for a CPL parameterisation of the equation of state $w$. A Big Rip occurs wherever $w_a >0$, which is shown by the majority of the figure, or $w_a = 0$ and $w_0 < -1$, indicated by the small coloured section where $w_a = 0$ and $w_0$ is between $-1.5$ and $-1$.}
\end{figure}

The equation of state $w$ can be parameterised in several ways, the most common of which is the CPL form \citep{Chevallier2001, Linder2003}, expressed in terms of the scale factor $a$:
\begin{equation}
w = w_0 + w_a(1-a). \label{CPL_eqn}
\end{equation} 
For this parameterisation, a Big Rip occurs whenever $w_a > 0$ even if $w_0 > -1$. Figure \ref{fig:Big_Rip_time_in_CPL_dark_energy} shows the time to a Big Rip for a CPL parameterisation of w.

\begin{figure}[h]
\includegraphics[width=8.5cm]{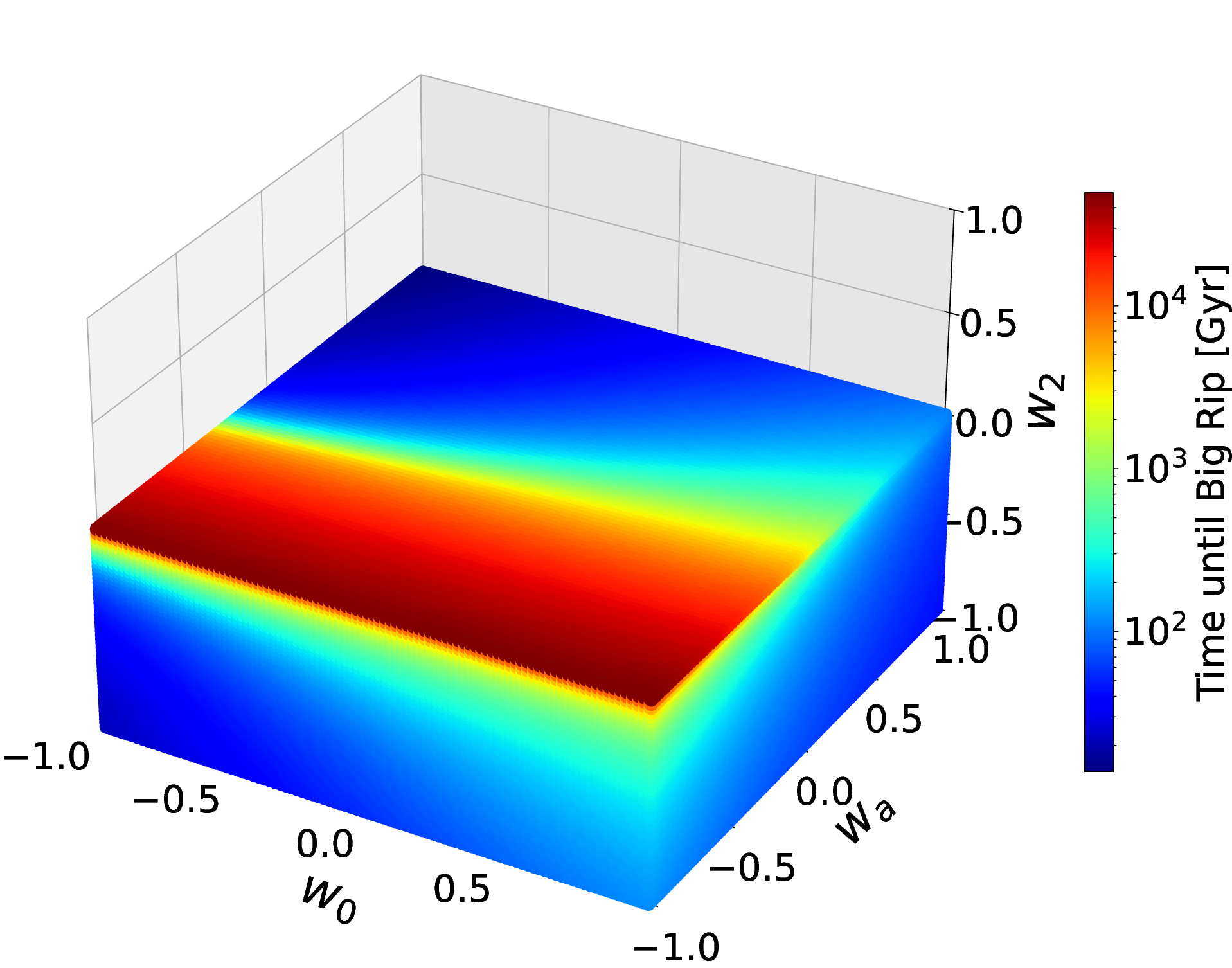}
\caption{\label{fig:Big_Rip_time_in_3-parameter_CPL_dark_energy}Time to the Big Rip for a three-parameter equation-of-state parameterisation. Where $w_2<0$, a Big Rip will occur regardless of the values of $w_0$ and $w_a$.}
\end{figure}

The parameterisation of $w$ can be extended to three parameters:
\begin{equation}
w = w_0 + w_a(1-a) + w_2(1-a)^2. \label{CPL_3param}
\end{equation} 
In this case, a Big Rip occurs whenever $w_2 < 0$, regardless of the value of $w_0$ and $w_a$.  Figure \ref{fig:Big_Rip_time_in_3-parameter_CPL_dark_energy} shows the time to a Big Rip for a three-parameter equation of state. 

\begin{figure}[h]
\includegraphics[width=8.5cm]{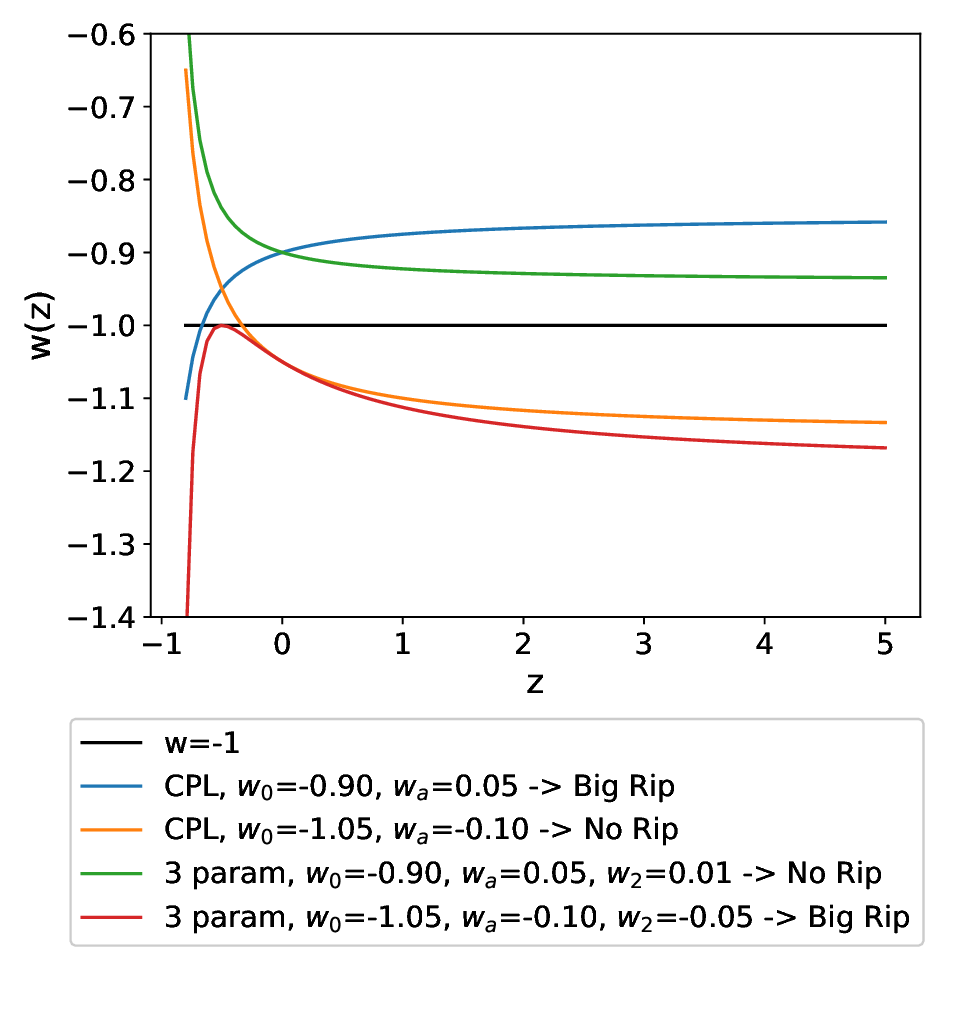}
\caption{\label{fig:w_close_to_-1}
Different parameterisations of the equation of state, all remaining close to $w=-1$ in the past, i.e. as probed by cosmological observations} can lead to either a Big Rip or no Big Rip in the future.
\end{figure}

The examples above demonstrate that a measurement of $w<-1$ is not, by itself, sufficient to predict the future evolution of the Universe. Different parameterisations that are almost indistinguishable over the observed redshift range can produce qualitatively different futures when extrapolated beyond the present epoch. The occurrence of a Big Rip therefore depends not only on the measured value of $w$, but also on how that measurement is extrapolated into the future.
As illustrated in Figure~\ref{fig:w_close_to_-1}, different parameterisations that remain close to $w=-1$ over the observed range can nevertheless predict qualitatively different future behaviour.


Recent results from the Dark Energy Survey (DES) supernova sample and the Dark Energy Spectroscopic Instrument (DESI) baryon acoustic oscillation measurements have provided evidence that the equation of state of dark energy may evolve with time. The DES five-year supernova sample found results suggestive of dynamical dark energy, with a preference for a present-day equation of state above $w=-1$ in the $w_0w_a$CDM parameterisation \citep{DES2024SN}. The first-year DESI results similarly favoured the region $w_0>-1$, $w_a<0$ of the Chevallier--Polarski--Linder (CPL) parameterisation when combined with cosmic microwave background (CMB) and supernova data. The preference for evolving dark energy reached $3.9\sigma$ when the DES supernova sample was used, compared with lower significances for other supernova compilations \citep{DESI2024VI}. The DESI Year 3 results retain a preference for dynamical dark energy, with a $3.1\sigma$ deviation from $\Lambda$CDM for the combination of DESI and CMB data, and higher significances for some combinations including supernova data \citep{DESI2025II}. These results do not, however, favour a present-day phantom equation of state ($w<-1$), as considered in the scenarios studied here. They nevertheless illustrate the importance of the assumed parameterisation and its extrapolation: constraints on $w$ over the redshift range probed by observations do not, by themselves, determine the ultimate fate of the Universe.

The parameterisation of the equation of state is not the only assumption underlying the standard Big-Rip scenario. The derivation also assumes that the Universe is exactly homogeneous and isotropic, as described by the FLRW metric. The observed Universe, however, contains structures on a wide range of scales, giving rise to shear and Weyl curvature that are absent from FLRW cosmology. 
It is therefore natural to ask whether the conclusion that $w<-1$ inevitably leads to a Big Rip survives once these inhomogeneous degrees of freedom are included.

\section{Silent universes and dark energy}\label{silent}

Assuming that one is able to define an average velocity field of matter around a local point, this velocity field can be used to define a spatial slice perpendicular to the matter flow. We adopt coordinates comoving with this average matter flow, such that the corresponding four-velocity is
\begin{equation}
u^a = (1,0,0,0),
\end{equation}
where the vanishing spatial components indicate that the matter is at rest with respect to the chosen comoving coordinates, while the temporal component defines the flow of proper time. This provides a $1+3$ split of the spacetime, with the projection tensor

\begin{equation}
h_{ab} = g_{ab} + u_a u_b,
\end{equation} 
playing the role of the spatial metric:
\begin{equation}
{\rm d} s^2 = g_{ab} {\rm d} x^a {\rm d} x^b  = h_{ab} {\rm d} x^a {\rm d} x^b - (u_a   {\rm d} x^a )^2.
\end{equation} 

The gradient of the velocity field can then be decomposed into the rotation $\omega$, shear $\sigma$, expansion rate $\theta$ and acceleration:

\begin{equation}
u_{a;b} = \omega_{ab} + \sigma_{ab} + \frac{1}{3} \theta h_{ab} - \dot{u}_a u_b,
\end{equation} 
where $\omega_{ab}$ describes the rotation of the flow, $\sigma_{ab}$ describes shear, and $\theta$ is the expansion scalar. The expansion scalar is the trace of the velocity gradient and is given by $\theta = u^a{}_{;a}$. The final term describes the four-acceleration of the fluid.

Applying the conservation equations ($T^{ab}_{;b} = 0$), Raychaudhuri's equation, and the Bianchi identities, one can show that Einstein's equations can be written as a set of dynamical equations for fluid properties and corresponding curvature 
\citep{Ellis1971, Ellis2009, Bruni1995, Ehlers1993, vanElst1997, Plebanski2006, Tsagas2008, Bolejko2018a, Lester2021, Lester2025}:

\begin{align}
&\dot{\theta} = -\frac{1}{3} \theta^{2} - 2 \sigma^2 -  4 \pi G \rho_m - 4 \pi G \rho_\Lambda(1+3w). \label{expansion} \\
&\dot{\sigma} = -\frac{2}{3} \sigma \theta + \frac{1}{\sqrt{3}} \sigma^2 - E. \label{shear} \\
&\dot{E} = - \theta E - \sqrt{3} \sigma E -  4\pi G \rho_m \sigma - 4\pi G \rho_\Lambda (1+w) \sigma. \label{weyl}\\
&\dot{\rho}_m = -\rho_m \theta. \label{matter} \\
&\dot{\rho}_\Lambda = -\rho_\Lambda (1+w) \theta. \label{lambda} \\
&\dot{a} = \frac{1}{3} a \theta. \label{scale}\\
& w = w_0 + w_a (1 -a), \label{eos}
\end{align}
where $\rho_m$ is the density of matter, $\rho_\Lambda$ is the density of dark energy, $\theta$ is the expansion scalar, $\sigma$ is the shear of the expansion, $E$ is the electric scalar of the Weyl curvature, $a$ is the scale factor, and $w$ is the equation of state of dark energy with $w_0$ and $w_a$ being constants. 

The scalars of shear and Weyl are defined as:

\[ \sigma_{ab} = \frac{1}{\sqrt{3}} \sigma \, {\rm e}_{ab},\] 
where
\[ {\rm e}_{ab} = h_{ab} - 3 n_a n_b.\]

The above reproduces the common notation
\[ \sigma^2 = \frac{1}{2} \sigma_{ab} \sigma^{ab}, \]
and
\[ E_{ab} = \frac{1}{\sqrt{3}} E \, {\rm e}_{ab}. \] 

The above set of equations is equivalent to the Einstein equations, i.e. it does not introduce any new information; rather it allows us to trace the evolution of the system by focusing on the evolution of the properties of the fluid (i.e. the source of the gravitational field) and its corresponding curvature. 
For the irrotational matter flow and silent case considered here, the magnetic part of the Weyl curvature is set to zero, leaving the electric part of the Weyl curvature as the relevant tidal degree of freedom.

\subsection{Homogeneous Universe}

One can 
further simplify the above equations by assuming a homogeneous and isotropic universe.
The homogeneity and isotropy require that the shear and the Weyl curvature vanish, i.e. the FLRW models are conformally flat and the evolution of a fluid reduces to a uniform expansion (or uniform collapse, i.e. with no rotation and no shearing). 

In such a case we get
\begin{align}
&\frac{\ddot{a}}{a} = -\frac{4 \pi G}{3} \rho_m - \frac{4 \pi G}{3} \rho_\Lambda(1+3w). \label{2ndFriedmann} \\
&\dot{\rho}_m = -3 \rho_m\frac{\dot{a}}{a}.  \\
&\dot{\rho}_\Lambda = -3 \rho_\Lambda (1+w)\frac{\dot{a}}{a}.  \label{DEIT}
\end{align}

In the case of $w<-1$, as seen from Equation (\ref{DEIT}), 
the density of dark energy increases with time. In addition 
the second term in Equation~(\ref{2ndFriedmann}) is positive
which leads to a positive feedback loop between increasing dark energy and increasing expansion, which ultimately leads to finite-time divergence of the energy density and expansion rate, resulting in the Big Rip (cf. Section \ref{bigrip}).
However, this conclusion follows from the assumptions of homogeneity and isotropy inherent in the FLRW framework; once additional degrees of freedom such as shear and Weyl curvature are included, the future evolution may differ from this idealised case.

\subsection{The role of shear and Weyl curvature}

As seen, the last term in Equation (\ref{expansion}), i.e. 
$-4\pi G\rho_\Lambda(1+3w)$,
is positive and it speeds up the expansion rate as long as $w<-1/3$. If $w < -1$ then for FLRW models this results in the scale factor growing, cf. Equation (\ref{scale}).
In the FLRW case, the expansion rate $\theta$ and matter $\rho_m$ are not sufficient to prevent divergence of the expansion rate and energy density of dark energy. In the case of inhomogeneous cosmology the shear $\sigma$ slows down the overall expansion rate. It is therefore of interest to check whether the presence of shear could inhibit the divergence of the expansion rate and energy density of dark energy and as a result prevent the Big Rip (cf. Section \ref{bigrip}). As can be seen from Equation (\ref{shear}), the evolution of shear depends on the Weyl curvature, which in turn depends on the dark energy equation of state. 
In the next section we solve these equations numerically and investigate how the presence of shear and Weyl curvature affects the divergence of expansion rate and consequently the Big Rip.
We will assume that the Universe contains inhomogeneous matter, but the dark energy fluid with its equation of state $w$ does not directly interact with matter and is homogeneous. 
This will allow us to maintain the silent-universe assumption.

\subsection{Initial conditions}
We take the present epoch, $t=t_0$, as the initial time for the numerical evolution. The expansion scalar $\theta$ is related to the Hubble parameter by $\theta=3H$ in the homogeneous and isotropic FLRW limit, so its present-day value is $\theta_0=3H_0$. The present-day shear and Weyl curvature are not independently specified observational quantities in our model; instead, we parameterise their amplitudes through the dimensionless inhomogeneity parameter $C$, following the linearly perturbed silent model \citep{Bolejko2018a}, the resulting initial conditions are therefore:

\begin{align}
& \theta_0 = 3 H_0, \\
& \sigma_0 = \frac{C}{\sqrt{3}}  H_0, \\
& E_0 = - \frac{4\pi G C}{\sqrt{3}}  (\rho_{m,0} + \rho_{\Lambda,0}), \\
& a_0 = 1, \\
& \rho_{\Lambda,0} = \Omega_\Lambda \frac{3 H_0^2}{8\pi G}, \\
& \rho_{m,0} = \Omega_m \frac{3 H_0^2}{8\pi G}. 
\end{align}

Here, $C$ is a dimensionless parameter used to scale the contributions of shear and Weyl curvature. 
In the linearly perturbed silent model around the homogeneous background, $C=\frac{1}{3}\delta$, where $\delta$ is the density contrast \citep{Bolejko2018a}.
The factor of $1/3$ arises from the linear perturbation relation between the density contrast and the perturbation of the expansion scalar. At the present epoch, where cosmic structures are in the non-linear regime, the value of $C$ is expected to be larger than unity. Its precise value is not universal, because $C$ effectively encapsulates the cumulative impact of structure-formation processes, such as mergers, tidal torques, and particle interactions, which contribute to the development of inhomogeneities and consequently to the shear and Weyl curvature \citep{Lester2021, Lester2025}. For this reason we treat $C$ as a free parameter, and test how its present-day value affects the future evolution of the Universe.

We then simulated the future evolution of the Universe by numerically solving \crefrange{expansion}{eos}, varying the rate of shear $\sigma$ and Weyl curvature $E$ through the parameter $C$. We used the \textit{Planck 2018} \citep{Planck2020} values of $H_0 = 67.66$ km s$^{-1}$ Mpc$^{-1}$, $\Omega_M = 0.3111$, $\Omega_\Lambda = 1-\Omega_M$ and $w_0 = -1.028$, and $w_a = 0.005$.

\section{Results}\label{results}

\begin{figure*}
\includegraphics[width=17.5cm]
{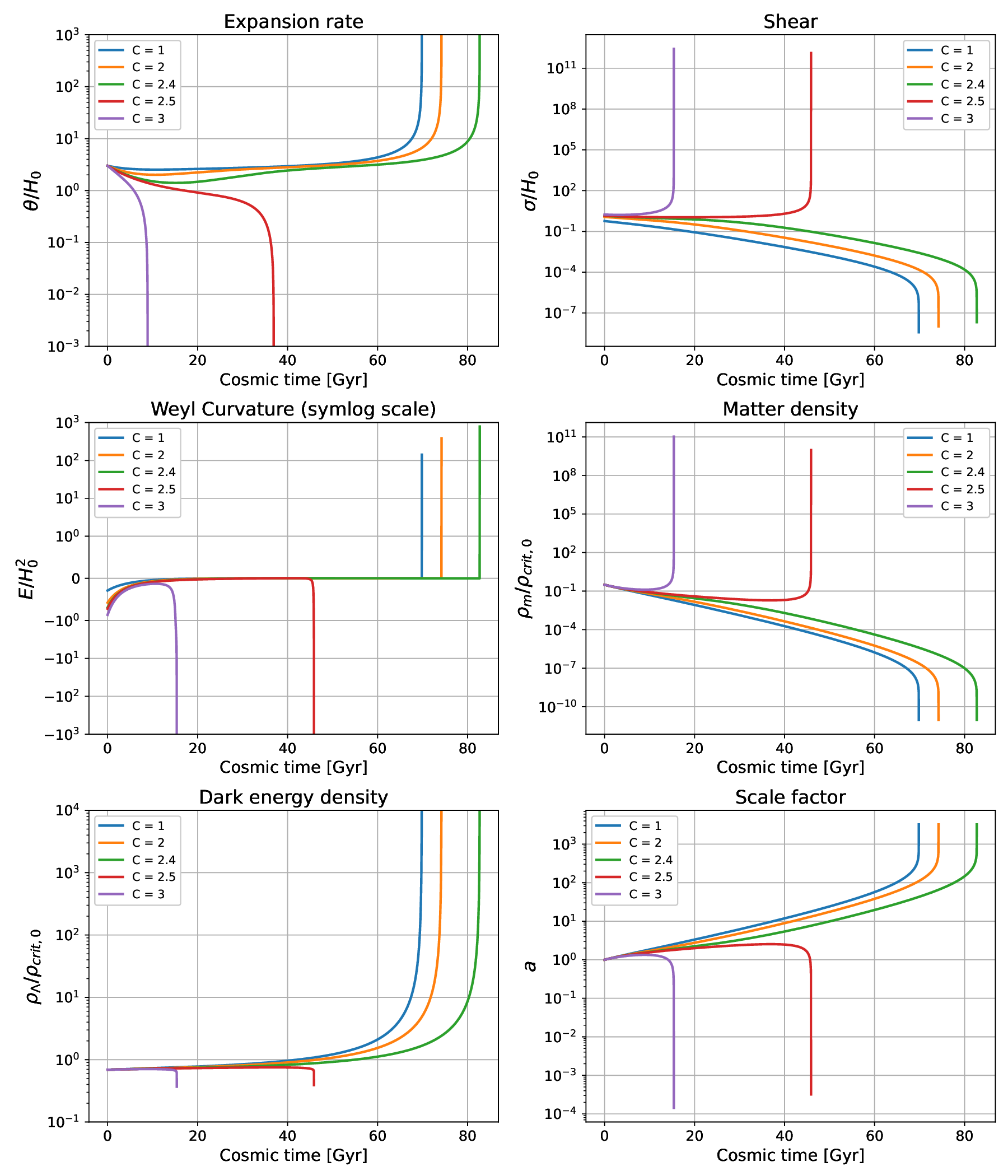}
\caption{\label{fig:6_eqn_shear_and_Weyl_curvature_subplots} 
Evolution of the expansion scalar ($\theta$), shear ($\sigma$), Weyl curvature ($E$), matter density ($\rho_m$), dark-energy density ($\rho_\Lambda$) and scale factor ($a$) for different values of the parameter $C$ and using the \textit{Planck 2018} value of $w_0 = -1.028$ and $w_a = 0.005$ \citep{Planck2020}. 
The figure shows that, for a value of $C \geq 2.5$, there is sufficient shear and Weyl curvature to prevent a Big Rip. The $y$-axis of the Weyl curvature figure uses a symlog scale: large positive values are plotted on a log scale, large negative values are plotted as -log(absolute value) and values near to zero are plotted on a linear scale, allowing both the sign and magnitude of $E$ to be visualised clearly across many orders of magnitude.}
\end{figure*}

We solved the system numerically after first nondimensionalising the quantities in
eqs.~(\ref{expansion})--(\ref{lambda}), i.e. $\sigma \rightarrow \sigma/H_0$, $E \rightarrow E/H_0^2$, and $\rho \rightarrow \rho/\rho_{\rm crit}$, where $\rho_{\rm crit}=3H_0^2/(8\pi G)$. The resulting dimensionless ordinary differential equations were integrated with an adaptive-step solver. The solutions were monitored for either divergence of the expansion rate  or collapse. The results are shown in Figure~\ref{fig:6_eqn_shear_and_Weyl_curvature_subplots}.

The principal result is that a phantom equation of state ($w < -1$) does not necessarily lead to the 
divergence of the expansion rate and energy density of dark energy
associated with a Big Rip once inhomogeneous degrees of freedom are included.
Figure~\ref{fig:6_eqn_shear_and_Weyl_curvature_subplots} shows the evolution of the expansion scalar $\theta$, shear $\sigma$, Weyl curvature $E$, matter density $\rho_m$, dark-energy density $\rho_\Lambda$, and scale factor $a$ for different values of the inhomogeneity parameter $C$. The background cosmological parameters adopt the \textit{Planck 2018} values \citep{Planck2020}: $H_0=67.66$ km\,s$^{-1}$\,Mpc$^{-1}$, $\Omega_M=0.3111$, $\Omega_\Lambda=1-\Omega_M$, $w_0=-1.028$, and $w_a=0.005$. For the range of initial conditions explored here, values of $C\geq2.5$ are sufficient to prevent the divergences associated with a Big Rip (cf. Section \ref{bigrip}), despite the equation of state remaining in the phantom regime throughout the evolution.

The Weyl-curvature panel in Figure~\ref{fig:6_eqn_shear_and_Weyl_curvature_subplots} uses a symmetric logarithmic (symlog) scale on the vertical axis. Large positive values are plotted logarithmically, large negative values as $-\log(|E|)$, 
and for values close to zero, a linear scale is used. This representation allows both the sign and the magnitude of $E$ to be visualised clearly over many orders of magnitude.

The transition between Big-Rip solutions and solutions where the Big Rip is avoided shows only weak dependence on the dark-energy parameters.
Decreasing $w_0$ by $\sim 0.1$ shortens the time to a Big Rip and increases the threshold value of $C$ required to prevent it by only $\Delta C \approx 0.1$; increasing $w_0$ produces the opposite trend. Similarly, increasing $w_a$ both reduces the time to a Big Rip and raises the critical $C$, while decreasing $w_a$ has the reverse effect. The qualitative behaviour is therefore governed primarily by $C$, with $w_0$ and $w_a$ introducing comparatively modest shifts.

The results suggest that sufficiently large initial inhomogeneities, represented here by the parameter $C$, can suppress runaway expansion.
For $C \geq 2.5$, the expansion rate decreases and may even become negative locally, indicating the onset of local collapse. In realistic environments, however, such collapse is likely mitigated by rotational support and by additional shear sourced at boundaries with neighbouring regions undergoing strong accelerated expansion, so the net effect is to brake the expansion rather than trigger a global crunch. 
As the expansion rate stabilises to a finite value or even stops locally, the source term driving phantom-energy growth in Equation~(\ref{lambda}) is correspondingly suppressed. This is the key mechanism by which the inhomogeneities prevent the Big Rip: the growth of shear and Weyl curvature reduces the local expansion rate, which in turn limits the growth of the dark-energy density, preventing the runaway feedback between phantom dark energy and expansion that produces the Big Rip in homogeneous FLRW cosmology. Thus, the avoidance of the Big Rip is not simply a consequence of the presence of inhomogeneities, but of their dynamical back-reaction on the local expansion.

\section{Curvature Conjecture}\label{conjecture}

In Section~\ref{bigrip}, we conjectured that, as the
Big Rip is approached, the four-dimensional Ricci
scalar diverges, while the intrinsic three-dimensional
Ricci scalar vanishes:
\begin{equation}
\lim_{\tau\to\tau_{\mathrm{BR}}^-}
{}^{(4)}R = +\infty,
\qquad
\lim_{\tau\to\tau_{\mathrm{BR}}^-}
{}^{(3)}R = 0.
\end{equation}

The divergence of the four-dimensional Ricci scalar
follows from the behaviour of the dark-energy density.
As shown in
Figure~\ref{fig:6_eqn_shear_and_Weyl_curvature_subplots},
the dark-energy density $\rho_\Lambda$ diverges
for $C<2.5$, corresponding to the Big Rip regime.
According to Equation~\eqref{DEBR}, this implies
\begin{equation}
{}^{(4)}R \to +\infty.
\end{equation}

The divergence of spacetime curvature is also reflected in the Weyl tensor. As shown in Figure~\ref{fig:6_eqn_shear_and_Weyl_curvature_subplots},
the Weyl curvature also diverges as the Big Rip is approached ($C<2.5$). Thus, the singular behaviour is not restricted to the Riemann and its Ricci part of the spacetime
curvature, but also the trace-free Weyl component also becomes singular.

The second part of the conjecture concerns the intrinsic three-dimensional curvature. Interestingly, despite the divergence of the Weyl curvature, Figure~\ref{fig:6_eqn_shear_and_Weyl_curvature_subplots} shows that the shear tends to zero, $\sigma\to0$, as the Big Rip is approached ($C<2.5$).

As the shear vanishes, the evolution equations for the expansion scalar (Equation~\eqref{expansion}) and the energy densities (Equations~\eqref{matter} and~\eqref{lambda}) approach their FLRW counterparts. The resulting asymptotic behaviour is therefore consistent with the first Friedmann equation. As a result, using Equation~\eqref{3R}, it is apparent that when the shear vanishes the intrinsic spatial curvature also approaches zero:
\begin{equation}
{}^{(3)}R \to 0.
\end{equation}

Consequently, within the class of inhomogeneous cosmological models investigated here, the numerical results support the curvature conjecture:
\begin{equation}
{}^{(4)}R \to +\infty,
\qquad
{}^{(3)}R \to 0
\quad \text{as} \quad
\tau\to\tau_{\mathrm{BR}}^-.
\end{equation}

\section{Conclusions}\label{conclusions}

The principal conclusion of this work is that a phantom equation of state ($w<-1$) is not, by itself, sufficient to imply that the Universe will end in a Big Rip. The standard prediction of a Big Rip follows only after additional assumptions are made regarding both the future evolution of the dark-energy equation of state and the homogeneity of spacetime.

In this paper we have examined both assumptions. First, we showed that different parameterisations of $w(a)$, while remaining almost indistinguishable over the observed redshift range, can predict qualitatively different futures when extrapolated beyond the present epoch. 
Secondly, we demonstrated that even parameterisations which produce the divergent expansion associated with a Big Rip in homogeneous FLRW cosmology need not do so once inhomogeneous degrees of freedom are included.
Within the silent-universe framework, shear and Weyl curvature provide a dynamical mechanism that moderates the expansion, allowing the Big Rip to be avoided despite the equation of state remaining in the phantom regime.

A further implication concerns the dynamical stability of local regions. In order to correctly predict the future outcome, one is also required to investigate the role of the local inhomogeneities, in particular their impact on the shear. In some of our simulations, when shear becomes sufficiently large, the expansion can be slowed to the extent that local collapse might naively be expected. However, physical effects absent from the silent-universe approximation would inhibit such collapse (e.g. rotation). Rotation contributes positively to the Raychaudhuri equation and would therefore stabilise regions against a local Big Crunch. In a realistic setting, where galaxies and clusters possess angular momentum, collapse of this kind is unlikely. Instead, rotation would provide an additional mechanism preventing both runaway expansion and re-collapse, reinforcing the stabilising role played by inhomogeneities.

An important qualification concerns the limitations of the silent-universe framework itself. 
The assumption of silence, introduced above, remains mathematically convenient but physically restrictive.
This simplifying assumption implies that, in our model, dark energy is strictly homogeneous, preventing the development of spatial variations in its density or pressure. This means that in a scenario where one region approaches an infinite expansion rate while an adjacent region expands much more slowly, the assumption of a silent universe breaks down, and cannot be relied on. Still, in such a case, when one region rapidly expands while an adjacent one does not, a substantial shear layer must develop between them. Such large shear would further slow down the expansion rate at the boundary, amplifying the effect of slowing the expansion rate and breaking away from the Big Rip. Such additional dynamical interactions are not captured in our model. Although a full treatment of such effects lies beyond the scope of the present study, it is plausible that the true behaviour would further amplify the stabilising influence of shear.
Nevertheless, the purpose of the present model is not to provide a complete description of nonlinear structure evolution, but rather to demonstrate that the assumption of exact homogeneity is sufficient to qualitatively alter predictions of the cosmic fate in phantom cosmologies.

Taken together, these considerations suggest a broader physical picture.  
If parts of the Universe were to approach the conditions required for a Big Rip, regions containing significant structure (such as galaxies or galaxy clusters) could develop substantial shear and Weyl curvature. 
These effects inhibit divergent expansion and therefore act as a protective mechanism. The situation may perhaps be considered analogous to classical fluid dynamics, where a Rayleigh-Taylor model of inviscid fluid (in which viscosity is ignored) develops a curvature singularity in finite time. Addition of a small amount of viscosity provides damping sufficient to avoid this scenario, resulting in regions of high vorticity rather than curvature singularities \citep{Forbes2009}.

Although our model is deliberately simplified and should be regarded as a proof-of-concept, the qualitative conclusion is that cosmic inhomogeneities can significantly alter the fate predicted by homogeneous phantom cosmologies. Rather than implying that a measurement of $w<-1$ determines an inevitable future singularity, our results demonstrate that the ultimate outcome depends on the interplay between dark-energy dynamics and the evolution of inhomogeneous degrees of freedom. In particular, structures such as galaxies and clusters generate shear and Weyl curvature that can oppose the runaway expansion required for a Big Rip. If a Big Rip were to occur in a more general cosmological scenario, the survival of bound structures would still depend on the detailed dynamics of local environments, as explored in previous studies of the fate of galaxies in phantom cosmologies \citep{Krauss2007, Bolejko2018b}. 
An interesting extension would be to investigate the converse situation, in which an underlying $w=-1$ cosmology with inhomogeneities produces an expansion history that could be interpreted by a homogeneous FLRW observer as evidence for $w<-1$. This would provide a complementary investigation of how inhomogeneities may influence the inferred nature of dark energy.
A complete description of the future fate of the Universe will therefore require models that go beyond the homogeneous FLRW approximation.

\section*{Data Availability}

Data sharing is not applicable to this article as no new data were created or analysed in this study.

\end{document}